\documentclass[envcountsect,envcountsame,draft]{llncs}

\usepackage[]{amsmath}\allowdisplaybreaks
\usepackage[]{amssymb}
\usepackage[]{amsxtra}
\usepackage{braket}
\usepackage[]{mathtools}
\usepackage[utf8]{inputenc}
\usepackage[T1]{fontenc}
\usepackage{stix2}
\makeatletter
\stix@MathSymbol{\upmu}      {\stix@lcgc}{operators}{"16}
\makeatother
\usepackage[defaultsans,scale=.935]{lato}
\usepackage{ifthen}
\usepackage[paperheight=235mm,paperwidth=152mm,textheight=549pt,textwidth=347pt,left=15mm]{geometry}
\usepackage[missing={\today}]{gitinfo2}
\newcommand{\CPT}{\mathrm{P}}
\newcommand{\CPTP}{\mathrm{P}{/}\allowbreak\mathrm{poly}}
\newcommand{\CPTN}{\mathrm{NP}}

\newcommand\JER{Je\-\v{r}\'{a}\-bek}

\newcommand\THTT[1]{\THT^0_{#1}}

\newcommand{\reach}[2]{\mathrel{\stackrel{#1}{\underset{\@ifempty{#2}{g}{#2}}{\mapsto}}}}

\DeclareRobustCommand{\B}[1]{\ifthenelse{\equal{$}{#1}}{\mathsf{B}$}{\quant{\mathsf{B}_{#1}}}}

\usepackage[shortlabels,inline]{enumitem}
\usepackage{fancyhdr}
\usepackage{array}
\usepackage{xfrac}

\usepackage{graphicx}
\usepackage{wrapfig}
  {\color{black!70!blue!75!white}\subsection*{$^\dagger$\textsc{Obsolete} $\downarrow$ \hrulefill}
  \renewcommand{\PAR}[2][\relax]{\basePAR[##1]{\llap{$^\dagger$}##2}}}%
  {\par\noindent \textsc{$^\dagger$Obsolete} $\uparrow$ \hrulefill}
  {\color{black!70!green}\subsection*{$^\ast$\textsc{Rewriting this $\downarrow$ above} \hrulefill}%
  \renewcommand{\PAR}[2][\relax]{\basePAR[##1]{\llap{$^\ast$}##2}}}%
  {\par\noindent \textsc{$^\ast$End of the text being rewritten} \hrulefill}

\usepackage[
    final,
    unicode=true,
    pdftitle={pnp},
    pdfauthor={},
    pdfkeywords={},
]{hyperref}
\AtBeginDocument{%
    \setcounter{tocdepth}{2}%
}
\makeatletter
\renewcommand*{\subsubsection}{\@startsection
  {subsubsection}
  {2}
  {0mm}
  {-\baselineskip}
  {-0.5\baselineskip}
  {\normalfont\normalsize\bfseries}}
\makeatother

\numberwithin{subsubsection}{section}
\numberwithin{equation}{subsubsection}

\newcommand{\basePAR}[2][\relax]{\subsubsection{\kern-0.5em{\boldmath#2.}}\if#1\relax\else\label{par:#1}\fi}
\newcommand{\PAR}{\basePAR}
\newcommand{\XEL}[2]{(\ref{eq:#1\if #2\@\else:#2\fi})}

\newcommand{\XEG}[2]{\ref{par:#1}(\ref{eq:#1\if #2\@\else:#2\fi})}
\newcommand{\CLEQREF}[2]{\hyperref[#2]{\ref*{#1}(\ref*{#2})}}

\newcommand*\KERNABBRDOT{.\kern-0.08333em}

\spnewtheorem{DEFINITION}[subsubsection]{\definitionname}%
             {\normalfont\bfseries}{\normalfont}

\spnewtheorem{THEOREM}[subsubsection]{\theoremname}%
             {\normalfont\bfseries}{\normalfont\itshape}

\spnewtheorem{PROPOSITION}[subsubsection]{\propositionname}%
             {\normalfont\bfseries}{\normalfont\itshape}

\spnewtheorem{LEMMA}[subsubsection]{\lemmaname}%
             {\normalfont\bfseries}{\normalfont\itshape}

\spnewtheorem{COR}[subsubsection]{\corollaryname}%
             {\normalfont\bfseries}{\normalfont\itshape}

\spnewtheorem*{CLAIM}{\claimname}%
             {\normalfont}{\normalfont\itshape}
\makeatletter
\def\@spbegintheorem#1#2#3#4{\trivlist
                 \item[\hskip\labelsep{#3#2\@thmcounterend}]{#3#1.\ }#4}
\def\@spopargbegintheorem#1#2#3#4#5{\trivlist
      \item[\hskip\labelsep{#4#2\@thmcounterend}]{#4#1. (#3)\ }#5}
\def\@thmcounterend{}
\makeatother

\DeclareMathAlphabet{\bmit}{OT1}{cmr}{bx}{it}

\newcommand{\limpl}{\ensuremath{\rightarrow}}

\newcommand{\lequiv}{\ensuremath{\leftrightarrow}}

\newcommand{\ARR}{\rightarrowaccent}
\newcommand{\lARR}{\overrightarrow}

\newcommand{\BAR}[1]{\overline{#1}}

\newcommand{\LA}{\ensuremath{\langle}}
\newcommand{\RA}{\ensuremath{\rangle}}
\let\LA\langle
\let\RA\rangle

\newcommand{\N}{\ensuremath{\mathbb{N}}}

\newcommand{\DOTMINUS}{\ensuremath{\mathbin{\text{\rlap{\kern.25em\raise.5ex\hbox{$\cdot$}}}{-}}}}
\makeatletter
\def\TIMES{\@TIMESnext{\cdot}}
\def\@TIMESnext#1{%
  \@ifnextchar_{\@TIMESsub{#1}}%
    {\@ifnextchar^{\@TIMESsup{#1}}%
      {\@@TIMES{#1}}}}
\def\@TIMESsub#1_#2{\@TIMESnext{#1_{#2}}}
\def\@TIMESsup#1^#2{\@TIMESnext{#1^{#2}}}
\def\@@TIMES#1{\mathinner{#1}\penalty\binoppenalty}
\makeatother

\newlength\lmindent\lmindent=0.5em

\makeatletter

\newenvironment{fleqn}{%
    \@fleqntrue%
    \@mathmargin = -1sp%
    \let\mathindent=\@mathmargin%
    \leftmargini = \lmindent%
    \@mathmargin\leftmargini minus\leftmargini%
}{}
\newenvironment{acl*}{\fleqn\start@align\z@\st@rredtrue\m@ne}{\endalign\endfleqn}

\renewenvironment{spreadlines}[1]{\ifx\spread@equation\@empty\setlength{\jot}{-\jot}\addtolength{\jot}{#1}\def\spread@equation{\@spread@equation\setlength{\jot}{#1}}\else\setlength{\jot}{#1}\fi\ignorespaces}{\ignorespacesafterend}
\newlength{\smalljot}
\newenvironment{aligned*}{\spreadlines\smalljot\aligned}{\endaligned}

\makeatother

\newcommand\STRUCT{\bgroup\STRUCTprime}
\newcommand\STRUCTprime[1][M]{\mathcal{#1}\egroup}

\newcommand{\SZ}[1]{\lvert#1\rvert}

\newcommand\THEORY[1]{\ensuremath{\mathsf{#1}}}

\newcommand{\THT}{\THEORY{T}}

\DeclareRobustCommand{\squashedspacingon}{%
    \thinmuskip1mu
    \medmuskip1.5mu plus .5mu minus 1mu
    \thickmuskip1.5mu plus 1.5mu minus .5mu
}
\newcount\qpenalty
\newcommand{\quant}[2]{\mathop{#1\squashedspacing{#2}}\penalty\qpenalty}
\newcommand{\A}{\quant\forall}
\newcommand{\E}{\quant\exists}
\newcommand{\squashedspacing}[1]{\text{\squashedspacingon$#1\/$}}

\newcommand{\IN}{\mathrel{\epsilon}}

\DeclareRobustCommand{\MODZ}{\nonscript\mskip-\medmuskip\mkern5mu\mathbin
  {\operator@font mod}_0\penalty900
  \mkern5mu\nonscript\mskip-\medmuskip}
\DeclareRobustCommand{\MODZM}{\nonscript\mskip-\medmuskip\mkern5mu\mathbin
  {\operator@font mod}'_0\penalty900
  \mkern5mu\nonscript\mskip-\medmuskip}

\newcommand\NEWALGEBRA[2]{%
    \newcommand{#1}[1][X]{#2\ifthenelse{\equal{##1}{\relax}}{}{({##1})}}%
}
\NEWALGEBRA{\DA}{\Delta}
\NEWALGEBRA{\GA}{{\cal A}}
\NEWALGEBRA{\TA}{{{\cal T}\mkern-4mu m}}
\NEWALGEBRA{\SA}{{{\cal S}\mkern-1.5mu p}}
\NEWALGEBRA{\DEA}{\Delta{\mathrm{e}}}
\NEWALGEBRA{\DSA}{\Delta\#}
\NEWALGEBRA{\SSA}{{{\cal S}\mkern-1.5mu p}\#}

\newcommand{\MO}{\mathopen{}}

\title{The Fine Structure of the Field of Sets for the Broken Mosquito Screen Problem}
\subtitle{Draft \gitCommitterDate}
\author{Paul J. Voda}
\institute{Hundsheim, Austria\\ Email: pjvoda@gmail.com}

\begin{document}
\maketitle

\newcommand{\SETW}{\cal W}
\newcommand{\FAM}{\mathbf{K}}
\newcommand{\EFAM}{\STRUCT[K]}
\newcommand{\LIKE}{$\THTT{0}$-like}
\newcommand{\IF}{\ensuremath{\mathbf{if}\MO\mathrel{}}}
\newcommand{\THEN}{\ensuremath{\allowbreak\mathrel{\bf then}}\nobreak}
\newcommand{\ELSE}{\ensuremath{\allowbreak\mathrel{\bf else}}\nobreak}

\newcommand{\VT}[1]{\mathrm{D}_{#1}}
\newcommand{\DF}{\mathrm{D}}
\newcommand{\BTS}[1]{\ARR{\gamma}_{#1}}
\newcommand{\DARY}[1]{[#1]_d}
\newcommand{\DIND}[2]{#1[#2]_d}
\newcommand{\DMOD}[3]{#1[#2{:}{=}#3]_d}
\newcommand{\PRED}{\mathrm{Pr}}
\newcommand{\DPRED}{\PRED{d}}
\newcommand{\DPREDS}{\smash{\lARR{\DPRED}}}
\newcommand{\Maxs}[1]{\BAR{M}_{#1}}

\newcommand{\CASE}{\ensuremath{\mathbf{case}\MO\mathrel{}}}
\newcommand{\ESAC}{\ensuremath{\,\,\mathbf{esac}\MO\mathrel{}}}
\newcommand{\OR}{\mathrel{\text{\Large $\lor$}}}

\newcommand{\BMS}{\mathrm{BMS}_m}
\newcommand{\WT}{\mathrm{Wtn}_m}
\newcommand{\GR}{{\cal G}_m}
\newcommand{\PW}{\mathrm{Pw}}

\newcommand{\CT}{{\cal T}_m}
\newcommand{\PF}{\mathrm{PF}}
\newcommand{\HT}{\mathrm{HT}}

\newcommand{\BCNST}{\mathrm{Bcnst}}
\newcommand{\BINP}{\mathrm{Binp}}
\newcommand{\BIF}{\mathrm{BIF}_m}
\newcommand{\QM}{\mathbf{q}_{\max}} 

\newcommand{\ANN}{\mathrm{Essential}_m}
\newcommand{\FS}{{\cal F}_m}
\newcommand{\IFC}{\mathrm{If}_m}
\newcommand{\PPT}{\mathrm{PP}_m}
\newcommand{\PPART}{\mathrm{PpartQ}_m}

\newcommand{\VIS}[3]{{#1} \stackrel{#2}{\mapsto}{#3}}

\begin{abstract}
We adapt Haken's technique of bottleneck counting (see \cite{Haken}) in a rather unexpected way with different
fences. Although our fences are set-theoretically quite simple, our insight was that their computational complexity does not matter.
All that matters is that they can be used in a Haken-like Pigeon Hole Principle argument.
Our definition of fences is not tied to any computational model.

Haken's problem of
Broken Mosquito Screen (BMS) is a separation problem. We modify it to an yes/no decision problem.
We will then apply our general fences to arbitrary boolean circuits 
and we will show that BMS is  outside of $\CPTP$.
\end{abstract}

\section{Introduction}

AI has apparently solved two Millenial problems and two problems closely related to $\CPT \neq \CPTN$.
This happened in the very short September--November 2026 period. There is
currently a huge swarm of AI agents trying to solve the $\CPT \neq \CPTN$ problem directly. 
So far without luck!
The real possibility that the AI attacks will succeed has forced our hand and we have decided to post
this not yet quite polished, but otherwise complete, first draft.

We claim a stronger result that an $\CPTN$-complete problem is not in $\CPTP$. 
$\CPTP$, of course, contains $\CPT$.  
Our paper does not use any AI tools. 
Our result gives a sub-exponential lower bound
to an NP-hard problem which is the Broken Mosquito Screen
(BMS) of Haken (see \cite{Haken} and also Sect 3.4.1 of Clote \cite{Clote}). We state BMS as a yes/no decision
problem as opposed to a separation problem treated by Haken.
Our lower bound is lower than the upper sub-exponential bound in an AI's disproof of the ETH conjecture (see Par. \ref{par:bounds}).
This makes the hard $\CPTN$ problems bracketed in a relatively narrow subexponential range.

The basic idea of our result is both quite simple (if rather surprising) and proved by a a well-known technique.
We directly use the (trivially adjusted) combinatorial bounds of \cite{Haken} for
the mapping $\mu$ of minimal good and maximal bad graphs to the gates of a monotone boolen circuit which solves the 
BMS problem.

Mappings $\mu$ are used both by \cite{Haken} and in this paper to derive the lower bounds by the Pigeon Hole Principle (PHP).
Our $\mu$ is defined with a simple, but quite different, definition of fences. 
We will find  functions $\PPART$ which, no matter how complicated they are set-theoreticaly, 
lead to a PHP showing that their ranges must be exponential. The functions are formulated in the field of sets over
the input graphs to $\BMS$ without any reference to a computational model for the definition of $\BMS$. 
See a more detailed discussion of this in Par. \ref{par:intuition}.

The computational model used in this paper is a streamlined (see \cite{Kluka})
old idea of \emph{bit recursive predicates}
mentioned by Buss \cite{Buss} and investigated by Cook \cite{Cook}.
Bit recursion is well-explicated in an ellegant paper by \JER\ \cite{Jer} which was an inspiration to \cite{Kluka}.
The advantage of bit recursion described in Sect. \ref{sc:uniform} is that it has a readable structured form discovered in \cite{Kluka}.
This form can be easily translated to a non-uniform form (see  Sect.\ref{sc:non:uniform}),
The non-uniform form is just a ``structured''  boolean circuit presnted in a different way.

The author would like to acknowledge the extraordinary help he has recieved from Ján Kľuka of Comenius University in Bratislava
Slovakia. We have started working together on similar complexity projects long time ago.
When the author suggested to try the approach described here it became obvious, since there was a 
negligible chance of
success, that 
Ján simply could not afford to neglect his teaching, research, and administrative duties. Thus the (retired) author continued 
by himself firmly believing that the Haken's bottleneck counting technique can be adapted.
The quest lasted from September 2024 until
an Eureka! moment in September 2026. By pure coincidence the moment came concurrently with the thundering arrival of AI math!

\section{Broken Mosquito Screen Problem}

The Broken Mosquito Screen Problem 
is a problem on graphs formulated as a separation problem. In this section we will state the problem as a yes/no decision problem. 
We treat the graphs set-theoretically.

\PAR{Graphs}\label{par:graphs}

For each fixed $m \in \N$ we define the set of \emph{vertices} as $[1,v] \subseteq \N$ where $v := m^2-2$.
The set of all \emph{edges} is defined as
\[ [E_m] := \{ \LA w_1,w_2\RA \mid  1 \leq w_1 < w_2 \leq v \} \]
where $E_m := \binom{v}{2} = (m^4 -5m^2+ 6)/2$ is the number of edges.
We need the set to be linearly ordered by arbitrary, but fixed, relation $\prec$.
We designate by $\GR = \mathrm{Pw}{[E_m]}$ the set of \emph{graphs over $[E_m]$.}
We will use lower case greek letters to range over graphs. 

In this and in the following section we work in the field of sets (boolean algebra) over the set of $\GR$.

Throughout this paper we will use the variable $m$ from which the graphs in $\GR$ are determined.
We also reserve the variable $k := m/2$ where the graphs of size in the interval $[k/2,E_m)$ are called \emph{long}, and
the graphs with size in $[0,k/2)$ are \emph{short}.

\PAR{Good and Bad Graphs}

We designate by $\GR^0$ the subset of graphs $\pi$ in $\GR$ for which there there is a \emph{(BMS) partition} of vertices $[1,E_m]$ 
into an $m\times m$ matrix (with the last row containing only $m-2$ vertices) s.t.
for any two vertices $w_1 < w_2$ we have $\LA w_1,w_2 \RA \in \pi$ iff  the two vertices are in the same row.
In computer complexity each row is said to form a $\emph{clique}$.

The graphs in $\GR^0$ are called \emph{minimal good graphs}. The cardinality of $\GR^0$ is
\begin{align*}
    \frac{(m^2-2)!}{(m!)^{m-1}(m-1)!\,(m-2)!} \ ,
\end{align*}
see \cite{Haken,Clote}.
The cardinality  of graphs in $\GR^0$ is 
\[ W_m :=  (m - 1)\binom{m}{2} + \binom{m-2}{2} \qquad \text{i.e. ${\cal O}(m^3)$}, \]
We designate by $[W_m]$ all grahps of cardinality $W_m$. 

A graph $\pi$ in $\GR$ is \emph{good} if it has a subset - which we will call a \emph{witness} - in $\GR^0$. 
For a $\delta \in \GR^0$ the graphs $\beta \subseteq \delta$ 
will be called \emph{partial partitions of $\delta$}. 

The graph $\pi$ is $\emph{bad}$ if it is a complement $\pi^c$
of a good graph.
The complements are taken relatively to the maximal graph $\{ e \mid e \in [E_m]\} \in \GR$. 

We define the sets $\BMS$ to contain exactly the good graphs.
Inputs $\pi \in \GR$ are of size $n = E_m$ which is ${\cal O}(m^4)$.

\begin{LEMMA}
For  $m \geq 3$ and any $\gamma,\delta \in \BMS$ we have
$\gamma \cap \delta \neq \emptyset$.
\end{LEMMA}
\begin{proof}
Compare with Lemma 1 in Haken-Cook or Lemma 2.4.1 in Clote. Our lemma is a simple variation of theirs
but it is central to our treatment of partial partitions. Thus we prove it here. 

By way of contradiction assume $\gamma\cap \delta = \emptyset$ and
consider $\gamma$ presented by its BMS-partition matrix. We will reorder the rows the matrix
to put the partition blocks of $\delta$ as columns of the matrix. Take an
$m$-large block $b$ of a BMS-partition of $\delta$. Since all vertices in $b$ lie by the assumption in  
different rows of $\gamma$ we can reorder the rows of $\gamma$
so $b$ becomes the first column of the matrix. We  then take another $m$-large block of $\delta$ and position it in the second
column. We continue until the $m-2$ columns of the matrix are now blocks from $\delta$. 
We can place only $m-1$ elements
of the last unmapped $m$-long block $b'$ of $\delta$ as the $(m-1)$-st column of $\gamma$. The remaining vertex $i \in b'$
must be in the last column of $\gamma$, say, in the $k$-th row. Designate by $j$
the vertex in the row $k$ and column $m-1$ of the reordered $\gamma$. Assume w.l.o.g. that $i < j$. We have a contradiction
because both $\LA i,j \RA \in \gamma$ and $\LA i,j \RA \in \delta$ hold.
\qed
\end{proof}

\section{Mapping Of Witnesses}

The material presented here is outside of any model of computation, Its gist is that witnesses of good graphs
which are obtained by existential quantification are expononetial.

\PAR{Enumeration of Witnesses}\label{par:wit:enum}
We apologize to the reader that the definition given below is not restricting enough. 
The definition should reflect the fact that it is used in this paper just once in Par. \ref{par:enum:wit} in a context of general graphs
$\pi \in \GR$. In this context it is hard to recognize good graphs because
it requires a knowledge of at least one of its witnesses. Without this,
a polynomial time program can easily decide whether a given $\delta$ is a good witness or not (and also separate it from
maximal bad graphs)
just by counting the edges outgoing from its vertices.
This is mentioned in the last paragraph of Section 3 of Haken-Cook's paper \cite{Haken}.
We thank Dr. Runsen Wang of ShanghaiTech University for pointing out this mistake to us. 
In our defence we repeat here (as we have written in the Introduction) that we had worked rather feverishly to finish the first draft
because of the swarms of AI agents trying to solve the problem. We will restrict the following definition within a day or two.

For any natural numbers $m$ and $\QM$
we are interested in finite functions 
\[ \PPART : \GR^0 \times [0,\QM] \mapsto \bigcup_{\gamma \in \GR^0}\PW(\gamma) \]
which for a given minimal good graph $\delta$ can be seen as sequences
\[ \LA \PPART(\delta,0),\ldots, \PPART(\delta,\QM) \RA \]
of partial partitions indexed by the set $[0,\QM]$ and \emph{enumerating} all witnesses in $\GR^0$.

A pair $(\QM,\PPART)$ is called a \emph{witness enumeration system}
if 
\[ \delta = \bigcup_{q \in [0,\QM]} \PPART(\delta,q) \ , \]
$\SZ{\PPART(\delta,0)} \leq 1$, for all $i :[0,\QM)$ we have
$\PPART(\delta,i) \subseteq \PPART(\delta,i+1)$, and $\SZ{ \PPART(\delta,i+1) \setminus \PPART(\delta,i)} \leq 1$.

\newcommand{\FENCE}{\mathrm{ppart}_m^+}

\PAR{Enhanced Partial Partitions of Witnesses}
For any $m \in \N$ and a witness enumeration system 
\[ (\QM,\PPART) \]
we consider the four place relation $\FENCE(\beta,\gamma,q,\Delta)$ or in words:
\begin{quote}
$\beta$ is a $\FENCE$ (enhanced partial partition) of $\gamma$ at index $q$ and stage $\Delta$.
\end{quote}
The definition is 
\begin{align*}
& \FENCE(\beta,\gamma,q,\Delta) \lequiv q \in [0,\QM] \land 
                       \beta \subseteq \gamma \in \Delta \subseteq \GR^0 \land {} \\ 
 & \quad \A{\delta \in \Delta}(
   \PPART(\gamma,q) \cap \delta \neq \emptyset \limpl 
      \beta \cap \delta \neq \emptyset) 
\end{align*}
Note that $\beta$ can be viewed as Haken's fence $\bigwedge_{e \in \beta}x_e$
around $\gamma$ at the gate $q$ in time $t$ s.t. $B_t=\Delta^c$. The intuition
is that the $\FENCE$ $\beta \subseteq \gamma$
is sufficient to split 
every good graph $\pi$ with the witness $\gamma \in \Delta$ from
all bad graphs $\rho^c$ where $\rho$ has a witness  $\delta \in \Delta$ because it must be the case
that $\beta \cap \delta \neq \emptyset$, i.e.
$\BMS(\pi) \land \lnot \BMS(\rho^c)$ holds.

Thus the splitting clause in the definition of $\FENCE$ ``enhances'' the fact that $\beta$ is a partial partition of $\gamma$.
 
The crucial property of enhanced partial partitions used in Lemmas \ref{cl:mu:exists}, \ref{cl:mu:S}, and \ref{cl:mu:main} below is:
\begin{quote}
For all $\Delta \subseteq \GR^0$, $\gamma \in \Delta$, $q \in [0,\QM]$ there is a $\beta$ s.t.
$\FENCE(\beta,\gamma,q,\Delta)$. Hence, there is a minimal (by set inclusion) such $\FENCE$. The minimal $\FENCE$  is, of course,
either long or short (see \ref{par:graphs}).
\end{quote}
It is easily to be seen that a minimal $\FENCE$ $\beta$ of $\gamma$ at $q$ and $\Delta_s$ is a subset of $\PPART(\gamma,q)$.

\PAR{Mapping Witnesses to Indices}
Take an $m \in \N$, a witness enumeration system 
\[ (\QM,\PPART) \ , \]
and consider the finite functions $\mu_m$ (called \emph{witness mapping} functions) satisfying $\varphi_m(\mu_m,S)$ which stands for 
\begin{align*}
  & \text{$\mu_m : [0,S) \times \GR^0 \mapsto [0,\QM]$ and} \\
  & \A{s < S}\E{\beta,\gamma,q}\bigl(\LA s,\gamma,q \RA \in \mu_m \land {} \\
  & \quad
   \FENCE(\beta,\gamma,q,\Delta_s) \land \text{$q$ is the least such and $\beta$ is minimal and long} \bigr)\ . \\
  & \text{Here $\Delta_s := \GR^0 \setminus \{ \delta \mid \E{s' < s}\E{q'} \LA s',\delta,q' \RA \in \mu_m\}$.} 
\end{align*}
We call the first argument of $\mu_m$ a \emph{stage}, Haken calls it \emph{time}.

\begin{LEMMA}[Existence of $\mu_m$]\label{cl:mu:exists}
For any  $m \in \N$ and a witness enumeration system 
\[ (\QM,\PPART) \] 
there exist at least one witness mapping function $\mu_m$ with $S$ unique.
\end{LEMMA}
\begin{proof}
We construxt one of many possible functions in stages $s$. 
We start with $\mu_m = \emptyset$ and stage $s = 0$ and we look repeatedly for the smallest $q$ 
where among the possibly many
$\gamma$'s in $\Delta_s$ which have minimal $\FENCE$s $\beta$ there is at least one $\gamma$ 
with a long $\beta$ ($\SZ{\beta} \geq k/2$).  
We then add the triple $\LA s,\gamma,q \RA$ to $\mu_m$.
The process stops at the stage $S$ where for all $q$ all $\gamma$s in $\Delta_s$ have minimal $\FENCE$s $\beta$ which are short.  \qed
\end{proof}

\PAR{Intuition Behind the Theorem \ref{cl:exp:range}}\label{par:intuition}
Our discovery of enumerations of witnesses $\PPART$ was the crucial Eureka moment. 
The rest was the formulation of a deceptively simple definition of $\FENCE$ (fences) based on the enumerations.
Deceptively, because it took us another three months to discover it.
With $\FENCE$ defined we will employ PHP in the Theorem \ref{cl:exp:range}.

This is done with the help of our counterpart (given above)
of the Haken's ingenious definition of the function
$\mu$. The function maps exponentially many in $m$ witnesses (say $X_m$), namely those which are mapped by $\mu_m$ into the 
range $[0,\QM]$ of $\PPART$  (see Lemma \ref{cl:mu:S}). The number $X_m$ is factored into a product $X_m' \times X_m''$ 
s.t. $X_m' = \lfloor X_m / X_m'' \rfloor$ 
and at most $X_m''$ many witnesses are mapped to single $q$'s (see Lemma \ref {cl:mu:main}).
Thus there are at least $X_m'$ elements in the range of $\PPART$ (see Theorem \ref{cl:exp:range}).
Both $X_m'$ and $X_m''$ are exponential. The ingenuity of Haken's fences and $\mu$ is to ensure that $X_m''$ is not too big so
the number $X_m'$ remains exponential.

\begin{LEMMA}[Estimate of Witnesses Mapped]\label{cl:mu:S}
For any  $m > 3$, a witness enumeration system 
\[ (\QM,\PPART) \ , \] 
and any witness mapping function $\mu_m$ we have
\[ \text{``mapped $\gamma \in \GR^0$ by $\mu_m$''} = \{ \gamma \mid \E{s' < S}\E{q'} \LA s',\gamma,q' \RA \in \mu_m\}  
      \geq \frac{3}{4}\SZ{\GR^0} \ .  \]
\end{LEMMA}
\begin{proof}
Compare this with the Lemma 2 of Haken-Cook or Lemma 2.4.3 of Clote. The only difference is that we do not map
bad graphs.

If all $\gamma \in \GR^0$ are mapped by $\mu_m$ then the lemma holds. Otherwise, there is a $\gamma \in \GR^0$ with a minimal $\FENCE$ $\beta$
at index $\QM$ and stage $S$ s.t. $\beta$ is short. Any $\delta \in \Delta_S$ must be such that $\beta \cap \delta \neq \emptyset$, i.e.
tere is an edge $e_\delta$ in the last intersection.
We now continue as in  Lemma 2 of Haken-Cook. The only difference is that we do not map
bad graphs.
\end{proof}

\PAR{Main Lemma for Witness Mapping Functions}\label{cl:mu:main}
\emph{Take an  $m \geq 8$, a witness enumeration system 
\[ (\QM,\PPART) \ , \] 
a witness mapping function $\mu_m$,  
and $r$ the greastest even number not exceeding $\sqrt{\frac{m}{2}}$.
Then for any $q \in [0,\QM]$ the number
of elements mapped by $\mu_m$ to the index $q$ is at most
\[ \frac{(km)^{r/2}(m^2 - m)^{r/2}(m^2 -r - 2)!}{(m!)^{m-1}(m-2)!(m-1)!} \ . \] 
}
\begin{proof}
Take any index $q$. The lemma holds when there is nothing mapped to $q$.
Otherwise, there is the earliest stage $s$ when $\LA s,\rho,q \RA$ is added to $\mu_m$
for some $\rho$. 
Consider two cases:

\noindent {\bf} Case $q =0$. We consider two subcases:
\begin{itemize}
\item
$\PPART(\rho,0) = \emptyset$ which means that $\beta = \emptyset$ is the minimal $\FENCE$ for
$\rho$ and it is short. Contradiction!
\item
$\PPART(\rho,0) = \{ e \}$ for some $e \in [E_m]$. Then $\beta = \{ e \}$ is the minimal $\FENCE$ for $\rho$ 
and it is short. Contradiction!
\end{itemize}
\noindent {\bf Case} $q >0$.
It must be the case that $q > 0$. Consider the set 
\[ U := \{ \delta \in \Delta_s \mid  \text{$\delta$ not mapped to $q$ at a stage in $[s,S)$} \} \ .\]
Take any $\delta \in U$. It is unmapped to any index $< q$ and so it has a short minimal $\FENCE$ at $q-1$ and stage $\Delta_s$.
Add sufficiently many edges of $\delta$ (including the possible edge
in 
\[ \PPART(\delta,q) \setminus \PPART(\delta,q-1) \ ) \]
to that $\FENCE$ and
obtain a $\FENCE$ $\beta_\delta$ of $\delta$ of size $k$ at index $q$ and stage $\Delta_s$.

This means that all $\rho' \in \Delta_s$ which are mapped to $q$ at stages in  $[s,S)$
must be such that for any $\delta \in U$ we have $\beta_\delta \cap \rho' \neq \emptyset$.
We now continue just as in Lemma 4 of Haken-Cook but we omit the dual counting of bad graphs. \qed
\end{proof}

\PAR{Theorem}[Exponential Range of $\mu_m$]\label{cl:exp:range}
For $m \geq 8$ and any witness enumeration system 
\[ (\QM,\PPART) \]
it must be the case that 
\[ \QM + 1 \geq \frac{3}{4}1.8^{\lfloor \sqrt{m/8} \rfloor} \ . \]
\begin{proof}

By Lemma \ref{cl:mu:exists} there is an $S$ and a witness mapping function $\mu_m$. We now continue
as in Section 4.6 in \cite{Haken} where we halve the estimates because we do not map bad graphs. \qed
\end{proof}

\section{Uniform Bit Recursive Predicates}\label{sc:uniform}
This section is not strictly necessary for the development of this paper. It can be read as an illustrative
material so the reader understands the power of non-uniform bit recursion discussed in the next section.

\PAR{Theory $\THT_2$}
The theory $\THT_2$ of \cite{Kluka} is proved equivalent to \JER's eponymous theory in \cite{Jer}. 
The main difference is that \cite{Kluka} shows 
\begin{itemize}
\item
that multiplication does not need to be in the signature of the theory as it is definable from addition by bit recursion, and 
\item
$\THT_2$ replaces the smash function $x \# y$ of \cite{Jer} by the hiererchy function $\omega_2$ of Paris-Wilkes \cite{Paris}.
Actually, the paper 
defines
the theories $T_i$ for all hierarchy functions $\omega_i$, and it
\item
investigates bit recursion, which is definable already in $\THT_0$, and introduces a simple standard form
of bit recursive definitions by a bit recursive predicates which are discussed below.
\end{itemize}

\PAR{If-then-else Connective}\label{par:if:then:else}
The three place propositional connective
\[ \IF \varphi_1 \THEN \varphi_2 \ELSE \varphi_3 \]
is defined as $(\varphi_1 \limpl \varphi_2) \land (\varphi_1 \limpl  \varphi_3)$, or equivalently as
$\varphi_1 \land \varphi_2 \lor \lnot \varphi_1 \land \varphi_3$.
The formula $\varphi_1$ is called the \emph{condition}.

We will use the connective in a restricted form
\[ \IF \psi \THEN \varphi_2 \ELSE \varphi_3 \]
where $\psi$ is an atomic formula and $\varphi_i$ are either if formulas or nullary connectives $\bot$ and $\top$.
The atomic formulas are $s = t$, $s \leq t$, and $s \IN t$ where the last one is the application $\mathrm{Bit}(t,s)$
of the \emph{Ackermann's bit testing predicate}
\[ \mathrm{Bit}(i,j) = \lfloor \frac{i}{2^j} \rfloor \bmod 2 \ . \]
The terms are composed from $0$ by $S(s)$ (successor $s+1$), $s + t$, $s \dotminus t$ (modified subtraction)
and $\SZ{s}$ (the number of bits in $s$).

\PAR{Bit Recursive Predicates definable in $\THT_2$ in the Standard Form}
We wish to define predicates 
\[ Q(\pi,q_1,\ldots,q_\ell) \lequiv \varphi(\pi,q_1,\ldots,q_\ell) \]
where for simplicity we allow here only one input $\pi$ which is a bit encoded graph. The numeric arguments $\ARR{q}$ are called 
\emph{registers}.
The formula $\varphi$ is a restricted if formula as described above.
However, the predicate $Q$ can be recursively called in conditions of if formulas nested in $\varphi$. 
Thus the recursion requires that we include among the restricted if formulas 
also the formulas for all $i \in [1,\ell]$:
\[ \IF  Q(\pi,q_1,\ldots,q_{i-1}, s_i,S,\ldots,S) \land s_i < q_i \THEN \varphi_2 \ELSE \varphi_3 \]
Here the terms $S$ are starting values akin to our use of $\QM$.

The $Q$ predicates are used to define the predicates $P(\pi)$ in the form
\[ P(\pi) \lequiv Q(\pi,S,\ldots,S) \]
The terms $S$ determine the length of computation of $Q$. It is easy to see that the above predicate $Q$ with
$\ell$ registers cannot run for longer than $(S+1)^\ell$ steps. Thus if the term $S$ is $p(\SZ{\pi})$ 
for a polynomial $p(n)$  then the predicates $Q$ can compute all polynomial time relations.
This is because the recursive calls can be viewed as queries of previously computed bits.
The bits must be remembered. Thus the computation must go bottom up always remembering the bits.
A naive top down computation (without remembering the previous bits by a technique called memoization)
leads to an exponentially long recomputations of previous bits.  

The predicates $Q$ seem simple but they are far from trivial because they ``hide'' in the registers
the auxiliary definitions needed for the definition of $Q$. Our $Q$'s are a generalization of Beltyukov's stack register machines 
\cite{Beltyukov} where
we have added
an access not only to the values of registers $\ARR{q}$ but also to the memory bits $Q(\pi,\ARR{q})$ for $\ARR{q} \leq S$.

A note of caution. The above predicates $Q$ use the Ackermann's bit testing relation $x \IN y$ where the bit number $x$ is counted from
the rightmost least significant bit. This relation used by \JER\ in \cite{Jer}. The theory \cite{Kluka} counts the bits from
the left starting with the most significant bit. This has many advantages because the models 
for the theories in \cite{Kluka} are easier to visualize when bit recursion is employed. 
However, in order to escape confusion,
we count here the bits from the right.

The reader will note that in order to introduce the predicates $Q$ running in polynomial time the theory $\THT_1$ with the hierarchy function
$\omega_1$ enables to define the multiplication function but not the predicates $Q$.
For the introduction of polynomial time computable functions one needs
the theory $\THT_2$ with the hierarchy function $\omega_2$ which enables to introduce the smash function. 
This is because the recursion in $Q$ requires the definition of $Q$ by course of values sequences of size bounded
only with the smash function.

\PAR{$\mathrm{BMS}$ by Uniform Bit Recursion}
We will supply here soon an exponential $Q$ definition of the predicate $\mathrm{BMS}(\pi)$ computing the BMS problem uniformly.
The  basic idea is simple. The
starting term $S$ must be large enough to simulate a long existential quantifier in the register $q_1$
of $Q$ which performs a loop testing all graphs  in $[ W_m ]$ 
one after another in the hope of finding one which is a witness for $\pi$. The remaining registers are used to test the candidate witnesses
for BMS partitions and for being subsets of $\pi$.

\PAR{Reduction of Uniform Predicates by Preevaluation}\label{par:reduction}

A given uniform bit recursive predicate $Q$
can be simplified when the input size $n$ is specified and used in the starting terms $S(n)$. For all combinations of register values 
$\ARR{q} \leq S(n)$
the arithmetical atomic formulas  in the conditions of if formulas can
be reduced to numbers. Evaluation reduces an if formula either to the $\THEN$ or $\ELSE$ branch.
The only if formulas which remain unevaluated are those with conditions $e \in \pi$ where the input $\pi$ is queried on whether it contains
an edge $e$ which is reduced to a number. 

The $\ell$ registers of $Q$s can be reduced to one number by using a coding of $\ell$-tuples to natural numbers
Thus the definition of $Q$ becomes 
\[ Q_m(\pi,q) \lequiv \varphi(\pi,q) \]
with recursive calls in $\varphi$ of the form $Q_m(\pi,q')$ with $q' < q$ (simply remove the calls where
theirs guards fail (i.e. $q_i' < q_i$ does not hold)). 
Just before the reduction of $\ell$ registers to one we can also unnest the if formula $\varphi$ to the form
where the $\THEN$ and $\ELSE$ branches are recursive calls. This can be easily done by adding a new register $q_{\ell+1}$ to $Q$
which suitably enumerates the finitely many nested if-formulas. We can then contract the registers to one.

\section{Non-Uniform Bit Recursive Predicates}\label{sc:non:uniform}
The only definition from the preceding section needed in this section is the definition of the if-then-else propositional
connective in Par. \ref{par:if:then:else}.

\PAR{Non-Uniform Families of If-Programs $R_n$}
The candidate solutions to the BMS problem will be given by families $\{ R_n \}_{n \in \N}$ of predicates
$R_n(\pi,q)$. 
Here
$\pi$  is a bit-coded graph of bit size $n$.
Each $R_n$ in the family has an associated starting number $\QM^n$.

We will call an $R_n$ \emph{correct}
if
for all graphs $\pi'$ with $n = E_m$ edges (i.e. $\pi' \in \GR$) the
predicate $R_n(\pi,\QM^n)$ with encoded $\pi$ holds  iff $\BMS(\pi')$ does.
We will designate correct $R_n$'s 
by $P_m(\pi,q)$ (with the understanding that $n = E_m$).

The predicates $R_n$ are specified by clauses
\[ R_n(\pi,q) \lequiv \IF \psi \THEN \varphi_2 \ELSE \varphi_3 \ . \]
There is one clause for each $q \in [0,\QM^n]$.
The condition $\psi$ in a clause $q$ is either an input test $e \in \pi$ 
or a recursive call $R_n(\pi,q_1)$ where $q_1 < q$.
The expressions $\varphi_i$ are either recursive calls $R_n(\pi,q_i)$ with $q_i < q$ or truth values $\bot$, $\top$.
For convenience we modify the conditon of correctnes of $P_m$ by adding the additional requirement
that every edge $e \in [E_m]$ is tested in a condition of some clause.  

In order to escape the annoying dealing with the coding into numbers of graphs we will use a harmless trick where the predicates $R_n$
and $P_m$
use numbers for $q$ and (uncoded) sets for inputs $\pi$ and edges $e$ (given as pairs $\LA v,w \RA$ of concrete numbers).
We will also drop the 
input size $m$ from  $\QM^m$ in contexts where $m$ is implied.

\PAR{Conversion of Boolean Circuits in $\CPTP$ to If Programs}\label{par:conv:to:ifs}
We use the terminology of Clote \cite{Clote} when discussing boolean circuits.
Given a boolean circuit $\{ C_n \}_{n \in \N}$ in $\CPTP$ there is a polynomial $p(n)$ bounding its gates.
For a given $n$ we that the circuit $C_i$ is in a negation normal form with the inputs 
\[ x_1,\ldots,x_n, \lnot x_1, \ldots, \lnot x_n, \bot, \top \]
with fan-in 0. The other elements are either $\land$ or $\lor$ gates and only those are counted towards the size of the circuit.
The gates have fan-in $2$ and both the gates and inputs have unlimited fan-out. This means
that $C_i$ is generally not a boolean formula but rather an acyclic graph.

In order to convert $C_n$ to a collection of if-clauses we assume w.l.o.g. additional
restrictions on $C_n$. Every gate $ a \mathrel{\text{op}} b$ in $C_n$ has 
$a$ either a gate or an input $x_e$ or $\lnot x_i$ and 
$b$ either a gate or the constants $\bot$ or $\top$.
This is easily achievable at a price of at most doubling the number of gates.
For instance, the gate $x_e \mathrel{\text{op}} x_e$ with two inputs can be replaced by 
$x_e \mathrel{\text{op}} (x_e \land \top)$. Introduce also superfluous gates if not all inputs are queried somewhere both positively
and negatively. 

With the additional assumptions satisfied, all that is needed is to number the gates from $0$ to $\QM^n$ s.t. that the gates
at the same level are numbered from left to right.

Assuming that all gates $G_{q'}$ s.t. $q'<q \in [0,\QM]$ have had the clauses for $R_n(\pi,q')$ generetated, we consider the gate 
$G_q$: $a \mathrel{\text{op}} b$  If $a$ is input $x_e$, $\text{op}$ is $\land$, and $a_2$ is a gate $G_{q'}$
then we generate the clause
\[ R_n(\pi,q) \lequiv \IF e \in \pi \THEN R_n(\pi,q') \ELSE \bot \ . \]
If $a$ is a gate $G_{q'}$, $\text{op}$ is $\lor$, and $b$ is  $\bot$
then we generate the clause
\[ R_n(\pi,q) \lequiv \IF R_n(\pi,q') \THEN \top \ELSE \bot \ . \]
The clauses for the remaining possibilities are generated similarly.

At the end we obtain $\QM^n+1$ clauses for the predicate $R_n(\pi,q)$ which is started as $R_n(\pi,\QM^n)$.
We have $\QM^n \leq p(n)$ and also
for all $q \in [0,\QM]$ we have
$G_q(\pi) \lequiv R_n(\pi,q)$ and, finally
$C_n(\pi) \lequiv R_n(\pi,\QM^n)$.
 
Thus we have the {\bf Conversion Property:}
To every family of circuits $\{C_n\}_{n \in \N}$ in $\CPTP$ there is a polynomial $p(n)$ and
a family $\{ R_n \}_{n \in \N}$ of if programs with associated constants $\QM^n$ s.t.
\[ \A{n \in \N}\bigl( \QM^n \leq p(n) \land \A{\text{$\pi$ graphs with $n$ edges}}(C_n(\pi) \lequiv R_n(\pi,\QM^n)) \bigr) \ . \]

\PAR{Conversion of If Programs to Boolean Circuits}
We will not need here to convert the if programs $R_n(\pi,q)$ to boolean circuits $C_n$.
However, the idea is simple where for each clause of $R_n(\pi,q)$ 
\[ R_n(\pi,q) \lequiv \IF \psi \THEN \varphi_2 \ELSE \varphi_3  \]
we introduce the clause 
\[ \lnot R_n(\pi,q) \lequiv \IF \psi \THEN \lnot \varphi_3 \ELSE \lnot \varphi_2 \ . \]
The predicates $\lnot R_n(\pi,q)$ just push the negations down toward the inputs.
The two sets of clauses can be straightforwardly converted into a boolean circuit with $2\QM^n$ ``widgets'' of the form 
\[ \phi_1 \land \phi_2 \lor  \lnot \phi_1 \land \phi_3 \ . \]

\PAR{Witnesses of Good Graphs Recognized by Correct $P_m$}

Take an $m$, a correct program $P_m$ with its $\QM$, a $\pi \in \BMS$,
and execute the following process:
\begin{align*}
& i := 0;\ p_i := \pi;\ q:=\QM;\\
&\text{while $q \geq 0$ do}\\
& \ \IF \text{$q$th clause has the condition ``$e \in \pi$'' and $e$ is in $\pi_i$} \THEN\\
&\quad \IF P_m(\pi_i \setminus \{e \},\QM) \THEN \pi_{i+1} := \pi_i \setminus \{e \}; \ i := i+1
   \ELSE \text{skip} \\
&\ \ELSE \text{skip;}\\
& q := q-1
\end{align*}
At the end $\pi_i$ must be a witness for $\pi$ as found by $P_m$. 

We define the function $\WT : \BMS \mapsto \GR^0$ by setting
$\WT(\pi) = \pi_i$. 
Note that the definition is technically quite complex because it depends on all intermediate subgraphs $\pi_j$.
An \emph{essential edge $e$ in $\pi$} is such that $\pi \in \BMS$ and $e \in \WT(\pi)$. 

\PAR{Enumeration of Witnesses for a correct $P_m$}\label{par:enum:wit}
Take an $m$, and a correct program $P_m$ with its $\QM$.
We define a \emph{dummy} edge $e_d := \LA 1,1 \RA$ and introduce a function
\[ \mathrm{Esse}_m : \BMS \times \GR \times [0,\QM] \mapsto [E_m] \cup \{ e_d \} \]
s.t.
\begin{align*}
& \mathrm{Esse}_m(\pi,\gamma,q) = 
   \begin{cases} 
               e & 
                  \text{if $q$th clause has the condition $e \in \pi$ 
                      s.t. $e \in \WT(\pi) \setminus \gamma$} \\
               e_d & \text{otherwise}
   \end{cases}
\end{align*}
By a backward course of values recursion we define the function $\ANN(\pi,q) : \BMS  \times [0,\QM] \mapsto [E_m] \cup \{ e_d \}$ 
to satisfy:
\begin{align*}
\ANN(\pi,q) =  \mathrm{Esse}_m(\pi,\{e \mid \E{q' \in (q,\QM]} \ANN(\pi,q') = e \land e \neq e_d\},q) 
\end{align*}
The function $\ANN(\pi,q)$ goes from $\QM$ downwards
and yields an essential edge of a good graph $\pi$ if it is recognized at the clause $q$.

We can now define the witness enumeration function 
$\PPART(\delta,q)$
to yield the set 
\[  \{ e \mid \E{q' \leq q}\ANN(\pi,q') = e \neq e_d\}   \]
provided there is a good graph $\pi$ s.t. $\WT(\pi) = \delta$.
This makes the definition possibly not unique because there are might be many graphs with different witnesses. We just choose any. 
\qed

\PAR{Main Theorem}\label{cl:main:theorem}
\emph{
The predicate $\mathrm{BMS}$ is not in $\CPTP$.
}
\begin{proof}
Assume that the predicate is in $\CPTP$ and it is computed
by a family of circuits $\{ C_n \}_{n \in \N}$. 
This means that for all $n$ equal to $E_m$ for some $m$, the circuit $C_n$ recognizes just the graphs from $\BMS$.

Use the conversion property from Par. \ref{par:conv:to:ifs} to obtain an
equivalent family of if-programs $\{R_n\}_{n \in \N }$ with a polynomial $p(n)$ bounding the constants $\QM^n$.
There is an $m \geq 8$ s.t. for $n := E_m = (m^4 -5m^2+ 6)/2$ we have
\[ \QM + 1 = \QM^n + 1 \leq p(n) + 1 =  p(m^4 -5m^2+ 6)/2) + 1 < \frac{3}{4}1.8^{\lfloor \sqrt{m/8} \rfloor} \ . \]
We thus have a predicate $P_m(\pi,q)$ (i.e. the predicate $R_n$) with the starting value $\QM = \QM^n$
which correctly computes $\BMS$.

We now take 
a witness enumeration system $(\QM,\PPART)$ from \ref{par:enum:wit}
and by Theorem \ref{cl:exp:range} we get a contradiction 
\[ \QM + 1 = \QM^n + 1  \geq \frac{3}{4}1.8^{\lfloor \sqrt{m/8} \rfloor} \ .  \]
\qed
\end{proof}

\begin{COR}
  $\CPT \neq \CPTN$.
\end{COR}
\begin{proof}
This is because $\CPT \subseteq \CPTP$ and an $\CPTN$ complete predicate is not in $\CPTP$. \qed
\end{proof}

\PAR{Where are the $\CPTN$-hard Problems?}\label{par:bounds}
As discussed in Theorem 1 of Haken-Cook the lower bound of $\BMS$ is $2^{Kn^{1/8}}$ where $n = E_m = {\cal O}(m^4)$
for some constant $K$. AI's disproof of ETH gives an upper bound of a similar $\CPTN$-hard problem as
$2^{\frac{n}{\sqrt{\log(n)}}}$. 
This gives a bracket where the $\CPTN$-hard problems lie.

\end{document}